\documentclass[10pt,conference]{IEEEtran}

\usepackage[T1]{fontenc}
\usepackage{booktabs}
\usepackage{graphicx}
\usepackage{cite}
\usepackage[nocheckfootnote]{flushend}
\usepackage[switch]{lineno}
\usepackage{xcolor}
\usepackage[hidelinks]{hyperref}
\usepackage{paper-metadata}
\usepackage{amssymb}

\title{SERSEM++: Block-Aware Membership Inference in Code Language Models}
\IEEEspecialpapernotice{\small 49th IEEE/ACM International Conference on Software Engineering (ICSE 2027), Competition Track}
\hypersetup{pdfsubject={SERSEM++: Block-Aware Membership Inference in Code Language Models}}

\author{Erkam Uysal}
\affiliation{%
  \institution{Bilkent University}
  \department{Computer Engineering}
  \city{Ankara}
  \country{Turkey}}
\email{erkam.uysal@ug.bilkent.edu.tr}
\orcid{0009-0002-2454-7628}

\author{Semih Çağlar}
\affiliation{%
  \institution{Bilkent University}
  \department{Computer Engineering}
  \city{Ankara}
  \country{Turkey}}
\email{semih.caglar@ug.bilkent.edu.tr}
\orcid{0009-0003-1311-5747}

\author{Serdar Kara}
\affiliation{%
  \institution{Bilkent University}
  \department{Computer Engineering}
  \city{Ankara}
  \country{Turkey}}
\email{serdar.kara@ug.bilkent.edu.tr}
\orcid{0009-0005-6238-0963}

\author{Kıvanç Kuzey Dikici}
\affiliation{%
  \institution{Bilkent University}
  \department{Computer Engineering}
  \city{Ankara}
  \country{Turkey}}
\email{kuzey.dikici@ug.bilkent.edu.tr}
\orcid{0009-0001-1709-9102}

\author{Sinem Sav}
\affiliation{%
  \institution{Bilkent University}
  \department{Computer Engineering}
  \city{Ankara}
  \country{Turkey}}
\email{sinem.sav@cs.bilkent.edu.tr}
\orcid{0000-0001-9096-8768}

\author{Eray Tüzün}
\affiliation{%
  \institution{Bilkent University}
  \department{Computer Engineering}
  \city{Ankara}
  \country{Turkey}}
\email{eraytuzun@cs.bilkent.edu.tr}
\orcid{0000-0002-5550-7816}

\renewcommand{\shortauthors}{Uysal et al.}



\begin{document}
\bstctlcite{ieeeAuthorList}
\makepapertitle
    
    \begin{abstract} Training data contamination compromises the reliability of code language model evaluations, motivating membership inference methods that determine whether a source file was included in the training corpus. One approach to membership inference is to average token representations across a source file to obtain a file-level representation. If membership evidence is concentrated in a single code block, averaging it together with the rest of the file may weaken that signal. We present SERSEM++, a white-box membership inference method that combines whole-file and block-level representations from a frozen target model. It trains membership probes on layer-wise averages of token representations and block-level representations aggregated through single-head attention, syntactic role pooling, and diversity-regularized multi-head attention. Combining these scores allows SERSEM++ to exploit both global and localized membership signals. With probes retrained for each target, evaluation on 2,500 labeled files from The Poisoned Chalice benchmark yielded ROC-AUCs of 0.8914 on StarCoder2-3B (up from 0.8226 for retrained SERSEM) and 0.8909 on Mellum-4B, outperforming whole-file only probes on both targets. True-positive rates at a 1\% false-positive budget were 24.2\% and 25.5\%, respectively. The results support combining global and local representations, while the additional benefit of syntactic boundaries remains uncertain.
\end{abstract}

\printpaperkeywords

\section{Introduction}
When a code benchmark overlaps with a model's training corpus, claims of generalization become difficult to substantiate~\cite{heap}, and code models can reproduce verbatim training code~\cite{yang2024}. Membership inference aims to determine whether a given example was part of a model's training set~\cite{shokri2017}. The Poisoned Chalice benchmark studies this problem at the level of whole source files~\cite{chalice2026,task}. For benchmark curation, useful detection must also limit false positives, which can cause previously unseen files to be incorrectly excluded.

Existing membership inference attacks extract membership signal from different parts of the model's computation. Min-K\% Prob averages the log probabilities of the least likely tokens~\cite{shi2024}. LUMIA trains membership classifiers on layer-wise averages of token representations~\cite{lumia}. Dikici et al. combined token weighting with hidden-state probes in SERSEM~\cite{10.1145/3803437.3807734}.

Source files contain structurally and semantically distinct regions that may exhibit different memorization characteristics. Al-Kaswan et al. found higher memorization rates for data-bearing fragments, such as dictionaries, than for program logic~\cite{alkaswan2024}. This variation motivates us to ask whether file-level pooling of token representations, as used in SERSEM~\cite{10.1145/3803437.3807734} and in probing attacks~\cite{lumia,liu2024probing}, may obscure membership evidence concentrated in individual code regions. We introduce SERSEM++, a white-box membership inference method that combines file-level representations extracted at multiple transformer depths with block-level representations of individual code regions aggregated through three pooling strategies. We investigate whether these local representations provide complementary membership signals, whether syntactic boundaries contribute beyond segmentation alone, and whether the observed performance can be explained by surface-level textual differences.
Our replication package includes the SERSEM++ notebook and validation scores.\footnote{\url{https://doi.org/10.6084/m9.figshare.35442190}}

\section{Methodology}
\subsection{File-level \& Block-level Representations}

\begin{figure*}[t]
\centering
\includegraphics[width=0.94\textwidth]{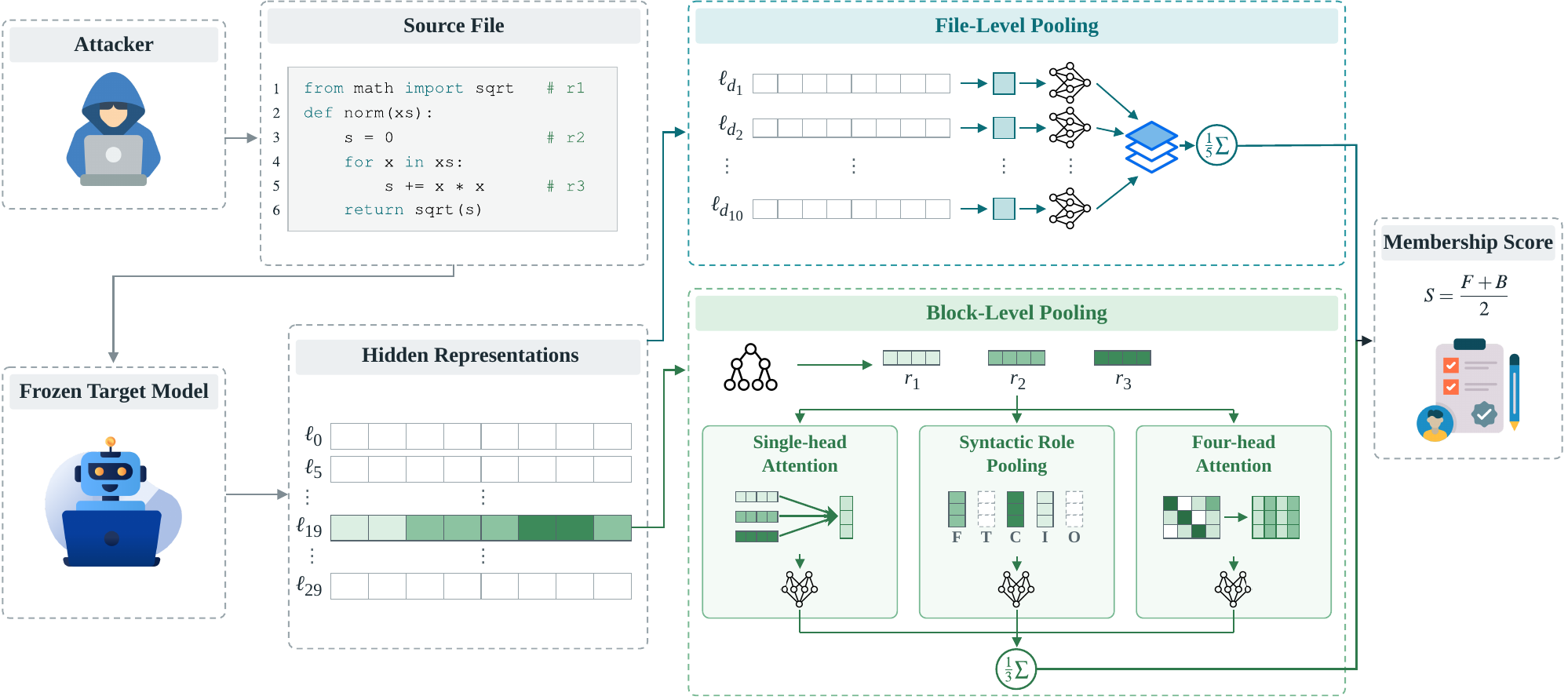}
\caption{Overview of the SERSEM++.
Hidden representations extracted from a frozen target
model are processed through two parallel branches,
with file-level pooling across selected layers and
block-level pooling using three complementary aggregation
mechanisms. The resulting standardized scores are combined
with equal weights to obtain the final membership score.}
\label{fig:overview}
\end{figure*}

SERSEM++ estimates whether a source file was part of the target model's training data by combining file-level and block-level representations (Fig.~\ref{fig:overview}). We extract both representations in a single forward pass through the frozen target model. We truncate each file to 60,000 characters and retain at most its first 2,048 tokens. For the \emph{file-level score}, we average token representations at ten relative transformer blocks 3, 5, 7, 9, 11, 13, 16, 19, 23, and 28 and train a separate membership probe
at each depth. We average the standardized scores of the five depths with the highest AUC on a held-out 10\% of the training pool. One ablation (Table~\ref{tab:cv}) averages all ten depth scores.

For \emph{block-level representations}, we use Tree-sitter~\cite{treesitter} to assign each token to its innermost enclosing code block or, when outside a block, to the corresponding top-level segment. We average the token representations within each region at transformer block 19. Single-head attention then forms a learned weighted mean of these region vectors. Following the multiple-instance learning paradigm ~\cite{ilse}, each file is treated as a bag of code regions with a single file-level membership label. Consequently, attention weights should not be interpreted as direct evidence of region-level memorization, which would require independent verification~\cite{carlini2021}. A related attention probe localizes bugs in code from file-level labels~\cite{stein2025bap}; here the label is membership.

SERSEM++ trains separate membership probes on three summaries of the same regions using single-head attention, syntactic role means, and multi-head attention with a diversity penalty (Section~\ref{sec:roles}). Each probe has 512 hidden units and a dropout rate of 0.2. We use AdamW with a learning rate of 0.001, binary cross-entropy loss with the applicable diversity penalty, and early stopping on development AUC. For each component, we standardize the scores of individual runs, average them across five random seeds, and standardize the result again. The block-level score $B$ averages and standardizes the scores of the three block-pooling components. The final membership score weights the standardized file-level score $F$ and block-level score $B$ equally: $S(x) = \left(F(x) + B(x)\right)/2$.


\subsection{Choice of Token Weights and Region Granularity}
Uniform token averaging and the token weights used in the released SERSEM code~\cite{10.1145/3803437.3807734} yielded similar validation AUCs in an initial comparison with 25,000 training files. We retained uniform averaging since it achieved comparable performance without requiring token-specific weights. Similarly, block-level pooling achieved performance comparable to joint pooling of statements, blocks, and functions in three-fold cross-validation (Table~\ref{tab:cv}), suggesting that pooling at additional granularities offered little benefit in this setting.

\section{Experiments and Results}
\subsection{Experimental Setup}
We evaluated SERSEM++ on StarCoder2-3B~\cite{starcoder,starter} and Mellum-4B base~\cite{mellum}, each with 30 transformer blocks and 3,072-dimensional hidden representations. End-to-end runs took 199.5 minutes on a TITAN RTX for StarCoder2-3B and 233.4 minutes on an RTX 2080 Ti for Mellum-4B. The StarCoder2 workstation had two Xeon Gold 6140 CPUs and 256~GB RAM, which is the same hardware used for SERSEM~\cite{10.1145/3803437.3807734}.

The benchmark derives its labels from The Heap, introduced by Katzy et al.~\cite{heap}. Files labeled as members have exact matches in both The Stack v1 and v2, whereas files labeled as non-members have no exact or near matches in either corpus~\cite{baselinepredictions}. For each target model, we independently extracted representations, trained membership probes on the 49,040 training files, and scored 5,000 validation files. Of these, 2,500 have public membership labels, comprising 245 members and 255 non-members for each of Go, Java, Python, Ruby, and Rust; all reported validation metrics use this labeled subset.

We report ROC-AUC and the highest true-positive rate (TPR) observed at a false-positive rate (FPR) of at most 1\%~\cite{lowfpr}. Threshold selection for practical deployment requires separate calibration. For StarCoder2 ablations, we additionally conduct three- or ten-fold cross-validation across all 51,540 labeled files, stratified by language and membership status.

\subsection{SERSEM++ on Two Target Models}
Table~\ref{tab:targets} compares the individual and combined components of SERSEM++ across both target models. On both targets, the block-level score $B$ outperformed the file-level score $F$ in AUC and TPR at 1\% FPR. We retain the combined score because it achieved the highest ROC-AUC on both targets. However, when the sole objective is to maximize TPR at FPR $\leq 1\%$, block-level probes alone are preferable on this validation set. The final StarCoder2 configuration achieved a Stage~1 public leaderboard score of 0.56284.

\begin{figure}[t]
\centering
\includegraphics[width=\columnwidth]{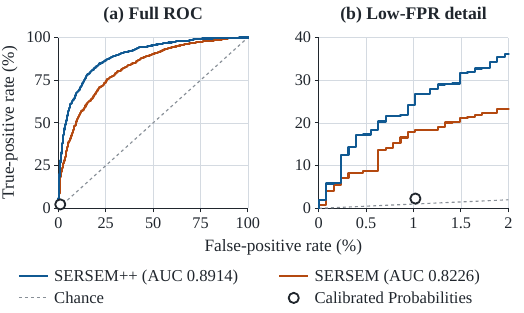}
\caption{ROC curves for SERSEM++ and SERSEM on the same 2,500 labeled StarCoder2-3B validation files. The circle marks the published Calibrated Probabilities result. The right panel expands the 0--2\% FPR range.}
\label{fig:roc}
\end{figure}

We retrained SERSEM on the same 49,040-file pool, adapting the released code~\cite{10.1145/3803437.3807734} while retaining its original 60/20/20 split. On StarCoder2-3B, SERSEM++ improved ROC-AUC from 0.8226 to 0.8914 and identified 78 more members at 12 false positives (296 vs.\ 218, Fig.~\ref{fig:roc}). The published binary predictions for Calibrated Probabilities~\cite{chalice2026,baselinepredictions} yield a single operating point. At 13 false positives, Calibrated Probabilities identified 28 members, SERSEM identified 224, and SERSEM++ identified 328.

\begin{table}[t]
\caption{Results on the same 2,500 labeled validation files.}
\label{tab:targets}
\centering
\begin{tabular*}{\columnwidth}{@{\extracolsep{\fill}}lrrrr@{}}
\toprule
 & \multicolumn{2}{c}{StarCoder2-3B} & \multicolumn{2}{c}{Mellum-4B} \\
\cmidrule(lr){2-3}\cmidrule(l){4-5}
Method & AUC & \shortstack{TPR\\[-1pt]{\scriptsize FPR $\leq 1\%$}}
       & AUC & \shortstack{TPR\\[-1pt]{\scriptsize FPR $\leq 1\%$}} \\\midrule
SERSEM & 0.8226 & 17.8\% & -- & -- \\
\midrule
File-level probes & 0.8692 & 19.5\% & 0.8639 & 17.1\% \\
Block-level probes & 0.8867 & 24.6\% & 0.8877 & 27.3\% \\
SERSEM++ & 0.8914 & 24.2\% & 0.8909 & 25.5\% \\
\bottomrule
\end{tabular*}
\end{table}

\subsection{Contribution of Block-Level Representations}
The ablations in this subsection and Table~\ref{tab:cv} isolate single-head block attention with an earlier configuration: probes with 128 hidden units and a dropout rate of 0.5. On the labeled validation files, with the selected-depth file predictor held fixed, adding block attention raised AUC from 0.8625 to 0.8713 and TPR from 20.7\% to 25.8\%, identifying 62 additional members under the same false-positive budget. Each ablation uses a matched file-level baseline.

\begin{table}[t]
\caption{Out-of-fold evaluation on 51,540 labeled files.}\label{tab:cv}
\centering
\begin{tabular*}{\columnwidth}{@{\extracolsep{\fill}}llrr@{}}
\toprule
Folds & Representation & AUC
      & \shortstack{TPR\\[-1pt]{\scriptsize FPR $\leq 1\%$}} \\\midrule
3 & File mean & 0.8355 & 18.5\% \\
  & Block attention alone & 0.8202 & 19.5\% \\
  & File + block attention & 0.8484 & 22.3\% \\
  & File + three-level attention & 0.8472 & 22.5\% \\
\addlinespace
10 & File mean & 0.8495 & 20.5\% \\
   & File + three-level attention & 0.8619 & 23.9\% \\
\bottomrule
\end{tabular*}
\end{table}

In three-fold validation, combining the file mean with block attention improved both AUC and TPR over either component alone (Table~\ref{tab:cv}). In ten-fold cross-validation, adding separate attention models over statements, blocks, and functions (three-level attention) increased AUC by 0.0124. TPR rose from 20.5\% to 23.9\%.

\subsection{Contribution of Syntactic Boundaries}

Unlike PAC~\cite{ye2024} and AST-PAC~\cite{astpac}, which perturb input code, SERSEM++ uses syntax to partition hidden states without modifying the input. We compared parsed blocks with equal-length and random segments of the same count per file, using three-fold cross-validation on 3,600 files balanced by language and membership. Local representations provide membership evidence, while the additional contribution of syntactic boundaries remains inconclusive. Combined with file-level representations through single-head attention, syntactic blocks achieved AUC gains of 0.0035 and 0.0069 over equal-length and random segmentation, respectively, with a TPR 0.1 percentage points lower than with equal-length segmentation.

\subsection{Syntactic Role Pooling and Attention Diversity}\label{sec:roles}
Syntactic role pooling categorizes code regions into function bodies, type bodies, control flow, imports, and other top-level code. For each category, the probe receives its mean vector and its share of the file's regions. Multi-head attention learns four attention distributions over the code regions, yielding four weighted representations that are concatenated before classification. Following Lin et al.~\cite{lin2017}, we utilize diversity regularization term: 
\begin{equation} \mathcal{L}_{\mathrm{div}} = \lambda \left\| A^{\top}A - I_4 \right\|_F^2, \label{eq:diversity} \end{equation} where $A \in \mathbb{R}^{R \times 4}$ contains the attention weights for $R$ code regions and $\lambda = 0.1$. This regularization encourages distinct attention distributions across heads.

With 128-unit probes on the StarCoder2 validation split, adding role pooling and diversity-penalized attention raised AUC from 0.8698 in a matched single-head rerun to 0.8803. TPRs were 26.5\% and 26.6\%. In three-fold cross-validation, increasing all probe widths to 512 and reducing dropout to 0.2 produced 0.8660 AUC and 24.13\% TPR for SERSEM++, compared with 0.8447 and 18.96\% for $F$ alone and 0.8580 and 23.29\% for $B$ alone. The paired AUC gain over the 128-unit configuration was 0.0071. The TPR change was 0.35 percentage points.

\section{Discussion and Limitations}
Following Meeus et al.~\cite{meeus}, we examined whether SERSEM++ exploits surface-level textual differences rather than membership information. An \(n\)-gram classifier achieved a cross-validation ROC-AUC of 0.6934, so textual features alone provide some membership discrimination. Nevertheless, SERSEM++ maintained ROC-AUCs between 0.825 and 0.862 within individual deciles of the classifier's scores, compared with 0.866 overall, suggesting that these textual signals do not fully account for its performance.

The benchmark labels indicate membership in The Stack rather than in each model's filtered training corpus. We evaluated about 65 configurations, mostly by cross-validation over all labeled files, which include the public validation files. The final runs did not use these labels for training or early stopping, but validation performance may be slightly optimistic, and the leaderboard is not independent, as it includes the same validation files. Finally, we used one benchmark, five programming languages, and two target models. Retaining only the first 2,048 tokens truncated 18.8\% and 24.8\% of files for StarCoder2 and Mellum, respectively, although averaging representations across up to four windows did not improve performance.

\section{Conclusion}
We presented SERSEM++, a white-box membership inference method for code language models that combines file-level and block-level representations. Incorporating block-level representations improved ROC-AUC from 0.8692 to 0.8914 on StarCoder2-3B and from 0.8639 to 0.8909 on Mellum-4B, while block-level probes alone achieved the highest detection rates at a 1\% false-positive rate budget. Comparisons with non-syntactic segmentation leave the additional contribution of syntactic boundaries inconclusive.

\section*{Acknowledgments}
We used OpenAI's ChatGPT to help draft and edit the manuscript for clarity. We reviewed, revised, and verified its output and take full responsibility for the manuscript's accuracy, originality, and integrity.

\bibliographystyle{IEEEtran}
\bibliography{references}
\end{document}